\documentclass[aps,prb,reprint,superscriptaddress,floatfix,longbibliography]{revtex4-2}
\usepackage[T1]{fontenc}
\usepackage{amsmath,amssymb}
\usepackage{bm}
\usepackage{graphicx}
\usepackage[colorlinks=true,allcolors=blue]{hyperref}
\newcommand{\numAngPin}{7}
\newcommand{\numBarErrMax}{7}
\newcommand{\numBarErrMin}{3}
\newcommand{\numCtwoCmMax}{6.6}
\newcommand{\numCtwoCmMin}{3.6}
\newcommand{\numDropCell}{260}
\newcommand{\numForceLiq}{13}
\newcommand{\numGamFree}{36.6}
\newcommand{\numGamPin}{59.1}
\newcommand{\numGamRigid}{97.2}
\newcommand{\numGapFastMax}{5.4}
\newcommand{\numGapFastMin}{4.1}
\newcommand{\numGapSlow}{3.7}
\newcommand{\numGapZero}{3.1}
\newcommand{\numHdragMax}{0.04}
\newcommand{\numHdragMin}{0.02}
\newcommand{\numHslip}{0.08}
\newcommand{\numLayers}{12}
\newcommand{\numPcCm}{0.8}
\newcommand{\numPcCmMax}{3.0}
\newcommand{\numPcCmMin}{0.4}
\newcommand{\numPinRise}{61}
\newcommand{\numRdrag}{0.91}
\newcommand{\numRfield}{0.82}
\newcommand{\numRlockMax}{1.22}
\newcommand{\numRlockMin}{1.20}
\newcommand{\numSfree}{0.55}
\newcommand{\numSpFastMax}{4}
\newcommand{\numSpFastMin}{2}
\newcommand{\numSpField}{0.4}
\newcommand{\numSpSlow}{1.2}
\newcommand{\numSpin}{0.24}
\newcommand{\numSwept}{11}
\newcommand{\numTiltS}{0.7}
\newcommand{\numTiltZ}{2.7}
\newcommand{\numWfieldMax}{8}
\newcommand{\numWfieldMin}{5}
\newcommand{\numWrotMax}{63}
\newcommand{\numWrotMin}{59}
\newcommand{\numWslip}{41}
\newcommand{\siXturn}{45}
\newcommand{\sxCvRelax}{0.6}
\newcommand{\sxDropArea}{153}
\newcommand{\sxFaultT}{10}
\newcommand{\sxForceMax}{5}
\newcommand{\sxHotCrystalR}{0.6}
\newcommand{\sxHotJump}{10}
\newcommand{\sxHotLost}{18}
\newcommand{\sxHotR}{0.95}
\newcommand{\sxLiquidR}{0.03}
\newcommand{\sxNetDrag}{17}
\newcommand{\sxNetNone}{79}
\newcommand{\sxPressMax}{1}
\newcommand{\sxStrainMax}{1}
\newcommand{\sxSxMax}{0.1}
\newcommand{\sxUniFreeMax}{2.6}
\newcommand{\sxUniFreeMin}{1.3}
\newcommand{\sxWrotScaledMax}{38}
\newcommand{\sxWrotScaledMin}{29}
\newcommand{\InSe}{In\textsubscript{2}Se\textsubscript{3}}
\newcommand{\bpp}{$\beta''$-\InSe}
\newcommand{\dirx}{$\langle 11\bar{2}0\rangle$}
\newcommand{\diry}{$\langle 1\bar{1}00\rangle$}
\newcommand{\VA}{V\,\AA$^{-1}$}
\newcommand{\Aps}{\AA\,ps$^{-1}$}
\newcommand{\mJm}{mJ\,m$^{-2}$}
\newcommand{\Cm}{\textit{Cm}}
\newcommand{\Pc}{\textit{Pc}}
\newcommand{\Ctwo}{\textit{C}2}
\begin{document}

\title{Lattice-preserving polarization rotation in $\beta''$-In\textsubscript{2}Se\textsubscript{3} under electric field and~interlayer~sliding}

\author{Rong-Hao Shi}
\email{smartsrh@hnas.ac.cn}
\affiliation{Institute of Materials, Henan Academy of Sciences, Zhengzhou 450001, China}
\affiliation{Erich Schmid Institute of Materials Science, Austrian Academy of Sciences, Leoben 8700, Austria}

\date{January 4, 2027}

\begin{abstract}
A direct current along the layers amorphizes nanowires of ferroelectric \bpp{} without melting, which could lower the power needed by phase-change devices.
The current also rotates the polarization.
It is unclear whether this rotation damages the lattice and helps to amorphize it, or leaves the lattice intact, as ferroelectric devices require.
We apply an in-plane electric field to a defect-free crystal or slide its layers past each other, using density functional theory and molecular dynamics with a machine-learning potential trained for this phase.
The uniform state with the polarization direction of the experiment is a saddle point between two states with alternately tilted polarization.
A field rotates the polarization of the whole crystal, whereas sliding turns it in opposite directions in neighboring bands.
Under both drives, the polarization turns by displacements of the central Se atoms, and the In lattice remains ordered at and above the drives that turn it.
Almost all the work of the field enters the crystal through these atoms.
On the time scale of the simulations, a single rotation under uniform drive therefore leaves the lattice intact.
For ferroelectric devices, this result suggests that the crystal tolerates a rotation of its polarization.
For phase-change devices, it points to vacancies, nonuniform sliding or excited carriers as the factors to control.
\end{abstract}

\maketitle

\section{Introduction}\label{sec:intro}

In a layered ferroelectric, the atoms that produce the polarization can shift inside a layer, and whole layers can slide across the van der Waals gaps.
In some crystals, the sliding alone reverses the polarization \cite{WuM2021}, as observed in MoS$_2$ \cite{Meng2022,Bian2024} and in yttrium-doped InSe \cite{Sui2024}.
An electric field or a current can therefore change the polar order, the stacking and the crystal structure of the same material.
\InSe{} shows all of these responses \cite{HanW2024,ZhengW2025}.
Its layers consist of five atomic planes.
The central Se atom has four In neighbors in the $\alpha$ phase and six in the phases $\beta$, $\beta'$ and $\beta''$.
The labels 1T, 2H and 3R denote different stackings of the layers.
The ferroelectricity of its $\alpha$ phase was predicted by calculations \cite{Ding2017} and then observed in thin flakes \cite{ZhouY2017,Cui2018,Wan2018}.
In the $\beta'$ phase, in-plane ferroelectricity has been reported at room temperature \cite{Zheng2018}, as well as antiferroelectric and ferrielectric stripes \cite{Xu2020,Chen2021,WangL2024}.
The antiferroelectric order persists in a single layer, where voltage pulses from a microscope tip convert it into a ferroelectric order and back \cite{ZhangZ2022}.
Small strains switch the ferroelastic domains of this phase \cite{Xu2021}.
Its antiferroelectric stripes appear in the 2H stacking and are absent in the 3R stacking \cite{Zheng2026}.
Thin films transform from $\alpha$ to $\beta'$ under tension and return to $\alpha$ when the tension is released \cite{ZhengX2022}.
In $\alpha$-\InSe{}, stacking also changes how the polarization switches \cite{WuY2024}.
Transitions between the $\alpha$ phase and the phases of the $\beta$ family can be driven by heat \cite{WuJH2023}, by femtosecond laser pulses \cite{GuoJ2025}, by a nanosecond pulse \cite{LiW2022} or by a current \cite{Zhang2025}, which makes the material a candidate for memory and neuromorphic devices \cite{HanW2024,TanY2023}.

Modi et al.\ recently added a further response \cite{Modi2024}.
Under a direct current along the layers, \bpp{} nanowires became amorphous over long distances at an estimated temperature far below the melting point.
The initial polarization of these nanowires lies along \diry{}, perpendicular to the applied field.
Sliding faults and nanoscopic domains appeared before the amorphous phase.
The authors proposed that the field and the carrier wind force rotate the polarization and create the faults.
Phase-change alloys of Ge, Sb and Te usually pass through the liquid before they become amorphous, although an electron beam can amorphize them without melting \cite{Jiang2019}, and electronic excitation lowers the required temperature in simulations \cite{LiXB2011}.
An electrical wind force starts the amorphization of Ge$_2$Sb$_2$Te$_5$ nanowires, where it moves dislocations until they jam \cite{Nam2012}.
In $\alpha$-\InSe{} nanowires, laser light causes amorphization far below the melting point, which was attributed to the weakening of bonds by excited electrons \cite{Mafi2012}.
In \bpp{}, however, rotation of the polarization and damage to the lattice occur in the same experiment.
From the measurements alone, it is difficult to tell which of them comes first.
Modi et al.\ also proposed that the rotation contributes to a disorder that builds up until the crystal collapses \cite{Modi2024}.
If the rotation by itself damaged the lattice, it would offer a way to make the crystal amorphous at low power, but it would also limit the use of the same crystal as a ferroelectric.
If the lattice survives the rotation, the polarization can be rotated without harm, and the amorphization has to be controlled through other features of the nanowires.

Previous calculations identify two soft motions inside a layer of \InSe{}.
In a monolayer, the central Se atom moves on a potential energy surface with the shape of a Mexican hat, and the direction of its offset costs little energy \cite{Huang2021,Tang2022}.
The in-plane polar motion has also been identified as the main driving force of the transition from $\beta$ to $\alpha$ in a monolayer \cite{Shuai2023}.
Uniaxial strain selects the direction of the offset \cite{Tang2022,GaoL2024,WuX2026}.
A strain of 1\% is sufficient \cite{Tang2022}.
In addition, the two halves of the layer can shear against each other through the central Se atoms.
This shear mode assists the transition from $\alpha$ to $\beta$ \cite{Huang2021}.
Sliding between layers is coupled to the polarization as well.
In bilayers of group-IV monochalcogenides, sliding by one lattice constant changes the polar order inside the layers \cite{Xu2022}.
In $\alpha$-\InSe{}, the friction between layers depends on their polarization \cite{Sun2022,Ru2026,Huai2027}, and so does the friction between \InSe{} and graphene \cite{ChengJ2022}.
Calculations of the friction in $\alpha$-\InSe{} keep the layers rigid or restrain their in-plane relaxation \cite{Ru2026,Huai2027}, which excludes the shear inside a layer.
Molecular dynamics with machine-learning potentials has described how $\alpha$-\InSe{} switches in an electric field \cite{Bai2024,Dai2025} and under bending \cite{BaiD2023}, and how the offsets of the central Se atoms in the $\beta$ family vanish on heating \cite{WangX2026}.
For \bpp{}, we are not aware of a comparison between the responses to a field and to sliding within one model.

Here we determine how the polarization of \bpp{} turns under drive and whether this damages the lattice.
We drive the crystal with an electric field along \dirx{}, as in the experiment, or by sliding the layers past each other.
A field acts directly on the ions, whereas sliding acts through the van der Waals gaps.
We also compare the free crystal with a crystal whose central Se atoms are held, in static calculations for sliding and in molecular dynamics for the field.
This comparison shows which part of the response passes through the central Se atoms.

\section{Methods}\label{sec:methods}

\subsection{Density functional calculations}\label{sec:dft}

Density functional theory (DFT) calculations were performed with the Vienna Ab initio Simulation Package \cite{Kresse1996} and the projector augmented-wave method \cite{Blochl1994,Kresse1999}.
We used the functional of Perdew, Burke and Ernzerhof (PBE) \cite{Perdew1996} with the D3 dispersion correction \cite{Grimme2010} and Becke--Johnson damping \cite{Grimme2011}, a plane-wave cutoff of 400\,eV and a $k$-point spacing of 0.25\,\AA$^{-1}$.
The In 4$d$ electrons were treated as valence electrons.

The polar states were relaxed in a cell of 20 atoms with 1T stacking, which contains four formula units (f.u.) in one layer.
Atomic positions and cell were relaxed until the forces fell below 0.003\,eV\,\AA$^{-1}$.
These relaxations were repeated with four other treatments of dispersion, namely D3 with zero damping \cite{Grimme2010}, many-body dispersion \cite{Tkatchenko2012,Ambrosetti2014}, the functional optB86b-vdW \cite{Klimes2011} and SCAN+rVV10 \cite{Peng2016}.

Interlayer sliding was calculated in a cell of two layers that are both polarized along \diry{}.
The cell has the lattice parameters of the paraelectric phase and was kept fixed during sliding.
After each displacement of the upper layer along \dirx{} or \diry{}, the atoms were relaxed until the forces fell below 0.01\,eV\,\AA$^{-1}$.
One In atom per layer was held in the plane to maintain the imposed displacement.
In a second set of calculations, the central Se atoms were pinned, which means that they were also held in the plane, while all atoms remained free to move along the layer normal.
For continued sliding over two periods, each step started from the relaxed structure of the previous one.
Born effective charges $Z^*$ were obtained from density functional perturbation theory \cite{Gajdos2006}.

\subsection{Machine-learning potential}\label{sec:mlp}

Eight universal potentials that we tested \cite{Batatia2025,BarrosoLuque2026,KimJ2026,Bigi2026,YangH2024,ZhangD2026,Rhodes2025,Bochkarev2024} overestimate the barrier for sliding along \dirx{} with free central Se atoms by factors of \sxUniFreeMin{} to \sxUniFreeMax{} (Supplemental Table~S8 \cite{SM}).
We therefore trained a MACE potential \cite{Batatia2022} on 4061 configurations calculated with PBE and D3(BJ).
Like other symmetry-adapted graph neural networks \cite{WangZ2021}, it preserves the translational and rotational symmetry of the interactions.
The configurations include strained crystals, layers displaced by sliding and by shear inside a layer, domain walls, crystals at finite temperature, and liquid and amorphous structures.
The potential has a cutoff of 6.0\,\AA{} and two interaction layers.
On structures that were left out of the training, its sliding barriers with free, pinned and rigid layers exceed the DFT values by \numBarErrMin{} to \numBarErrMax{}\%, and it reproduces the energy order of the polar states.
The root-mean-square error of the forces is at most \sxForceMax{}\% of the root-mean-square DFT force for crystals and \numForceLiq{}\% for liquid and amorphous structures.
Because of this larger error, we apply the potential only to the crystalline state.
Details of the training and the validation are given in the Supplemental Material (Sec.~S6).

\subsection{Driven molecular dynamics}\label{sec:md}

Molecular dynamics (MD) simulations were run in a periodic cell of 1600 atoms with four layers and dimensions of about $32\times35\times38$\,\AA$^3$, using the Atomic Simulation Environment \cite{Larsen2017} to evaluate the potential.
The equations of motion were integrated with a time step of 2\,fs and a Langevin thermostat in the BAOAB splitting \cite{Leimkuhler2013}.
Because the thermostat acts on the velocities relative to the center of mass of each layer, it does not oppose sliding.
A Berendsen barostat \cite{Berendsen1984} kept the pressure along each axis near zero.
Unless stated otherwise, the driven simulations were run at 200\,K, because the starting polar state of the model is retained only below about 225\,K.
Three independent samples, referred to as seeds, were equilibrated for 50\,ps and then driven for 100\,ps.
One seed was also driven at 410\,K, the temperature estimated for the nanowires under current \cite{Modi2024}.

The electric field $E$ along \dirx{} was applied as a force $Z^*_iE$ on each atom $i$, with the Born effective charges of the starting state, as in earlier simulations of $\alpha$-\InSe{} \cite{Dai2025}.
Sliding was imposed by a drag.
The center of mass of each layer was coupled by a spring to an anchor that moves at constant velocity along \dirx{}, the direction of the current in the experiment.
In additional simulations, the anchors move along \diry{}.
The velocities of the four anchors were drawn at random for each seed, with zero mean and a root-mean-square value that we call the drag speed.
Unequal velocities represent the uncoordinated sliding of layers in the experiment.

In a further set of simulations, without drive and in the strongest field, the joints were locked.
In contrast to the pinned atoms of the static calculations, the locked atoms can move with their layer.
Two harmonic restraints with a stiffness of 10\,eV\,\AA$^{-2}$ held the in-plane position of each central Se relative to its six In neighbors, and the in-plane position of the three In above it relative to the three In below it.
Both were held at their values in the relaxed starting state.
The restraint forces on each layer add up to zero.

\subsection{Structural measures}\label{sec:measures}

We describe the in-plane distortion of a layer with three vectors.
The offset $P$, which measures the local polarization, is the position of a central Se atom relative to the centroid of its six In neighbors.
Because the Se ions are negatively charged, a field along $+x$ drives $P$ toward $-x$.
The plate offset $s$ is the centroid of the three In above the central Se relative to the centroid of the three In below it.
The deformation $h$ is the position of an outer Se atom relative to the centroid of its three In neighbors.
For the MD simulations, $s$ and $h$ are averaged over each layer in every frame, which removes the thermal motion of single atoms.
We report the root mean square of $s$ and $h$ over layers and time.
When a layer slips internally by a lattice constant, its joints acquire new In neighbors, and $P$ and $s$ are measured relative to these.

The offset of a central Se atom is called frozen if its average over the last 50\,ps retains at least half of the typical instantaneous length.
Each frozen offset is assigned to $x$ or $y$, whichever axis is closer.
The order of the In lattice is measured by the intensity of the in-plane diffraction peaks of the In atoms, calculated for each layer and divided by its value before the drive.
We regard the order as lost when this ratio falls below one half.
For comparison, the ratio decreases to about \sxHotCrystalR{} at 1100\,K and to less than \sxLiquidR{} in the liquid when the undriven crystal is heated.
The registry between layers is measured in the same way from the diffraction peaks that depend on the relative position of the layers.
The work of the field and of the drag was accumulated during each simulation.
Structures were rendered with OVITO \cite{Stukowski2010}.

The scripts for the simulations, the data analysis and the figures were written with Claude Opus 5.5 and 5.6 (Anthropic) in Claude Code.
The main analysis scripts were tested on synthetic data with known results.
Further use of this tool is described in the AI Use Disclosure.

\section{Results}\label{sec:results}

\subsection{Uniform polar state as a saddle point}\label{sec:saddle}

\begin{figure*}[t]
\centering
\includegraphics[width=\textwidth]{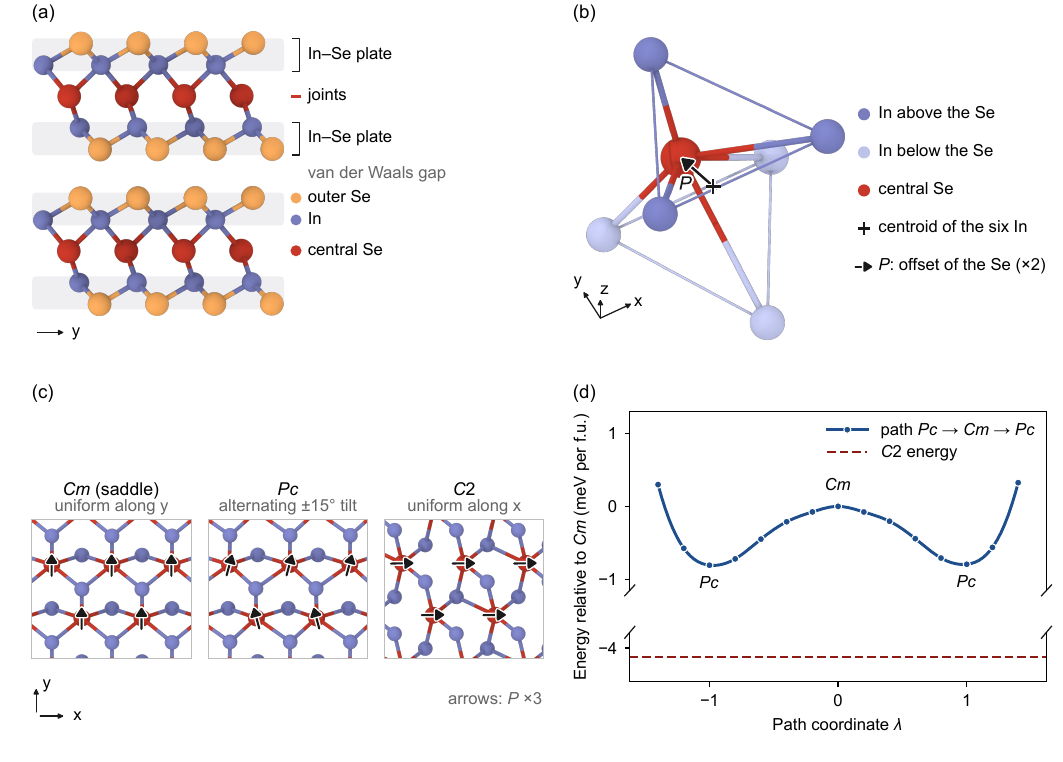}
\caption{Structure and polar states of \bpp{}. (a) Two layers in the \Pc{} state, viewed along $x$. Gray bands mark the In--Se plates. (b) One joint, with the three In above the central Se drawn dark and the three below drawn light. Thin lines connect the In of the same plate. The arrow $P$ is drawn at twice its length. (c) The In and central Se atoms in the three polar states, viewed along the layer normal. The outer Se atoms are omitted. (d) DFT energy along the straight path from \Cm{} at $\lambda=0$ to the two mirror-related \Pc{} states at $\lambda=\pm1$. The curve is a cubic spline through the calculated points. The dashed line gives the energy of \Ctwo{}, which does not lie on this path. This figure and Figs.~\ref{fig:sliding}--\ref{fig:lock} were drawn by scripts that were written with Claude Code.}\label{fig:states}
\end{figure*}

Each layer of \bpp{} consists of five atomic planes in the order Se--In--Se--In--Se (Fig.~\ref{fig:states}(a)).
An outer Se plane and the In plane bonded to it form an In--Se plate.
The central Se plane connects the two plates.
We call a central Se atom with its six In neighbors a joint (Fig.~\ref{fig:states}(b)).
The axes $x$ and $y$ point along \dirx{} and \diry{}.

The central Se atom does not sit at the center of its six In neighbors, and its offset $P$ makes the layer polar.
The polarization measured in the nanowires lies on average along $y$ \cite{Modi2024}.
The simplest state with this direction has the same offset at every joint and has the space group \Cm{} (Fig.~\ref{fig:states}(c)).
We find that this uniform state is unstable.
When the central Se atoms are displaced slightly along $\pm x$ in alternate rows, the structure relaxes to a state of space group \Pc{}, in which $P$ is tilted by about $15^\circ$ from $y$ with alternating sign.
The two choices of sign give two equivalent \Pc{} states, and \Cm{} is the saddle point between them (Fig.~\ref{fig:states}(d)).

The \Pc{} state lies \numPcCm{}\,meV per f.u. below \Cm{}.
All five treatments of dispersion give a saddle point at \Cm{}, with an energy gain between \numPcCmMin{} and \numPcCmMax{}\,meV per f.u. (Supplemental Table~S1).
With a denser $k$ mesh and a higher cutoff, the gain for PBE-D3(BJ) amounts to \sxCvRelax{}\,meV per f.u. (Supplemental Material, Sec.~S2).
Because the $x$ components of neighboring rows cancel in \Pc{}, its net polarization still points along $y$.
\Pc{} is therefore consistent with the measured average direction as well, and we use it as the starting state.
Tilted offsets were proposed earlier for the low-temperature $\beta''$ phase on the basis of scanning tunneling microscopy \cite{Chen2021}.
A calculation for a monolayer placed a tilted state below the uniform polar states \cite{WuJ2021}.
A phase with a cell of the same size as that of \Pc{} forms in thin flakes below about 180\,K \cite{ZhangF2019} and was also imaged in single layers on graphene \cite{ZhangZ2022}.
Its calculated polarization points along $x$ \cite{ZhangF2019}, whereas the net polarization of \Pc{} points along $y$.
For offsets that are uniform, calculations for a monolayer disagree.
One found shallow minima along $y$ \cite{Huang2021}, another found unstable phonons for one of the two orientations along $y$ \cite{WuX2026}, and a third found the state along $y$ at the top of the barrier between two states along $x$ \cite{GaoL2024}.
In the bulk crystal, our results show that the uniform state along $y$ is the saddle point that connects two tilted states.

A uniform state with $P$ along $x$, of space group \Ctwo{}, has a lower energy than \Cm{} and \Pc{}.
Its energy lies \numCtwoCmMin{} to \numCtwoCmMax{}\,meV per f.u. below \Cm{} in the five treatments, in agreement with earlier calculations that favor $x$ \cite{Modi2024,Tang2022,WuX2026}.
The \Pc{} state, with its net polarization along $y$, is thus metastable, as proposed for the nanowires \cite{Modi2024}, and rotation of $P$ toward $x$ lowers the energy.
The stability of the low-temperature state calculated for thin flakes, in which the offsets are tilted alternately from $x$ \cite{ZhangF2019}, depends in the bulk crystal on the treatment of dispersion.
It relaxes to \Ctwo{} in three treatments, including PBE-D3(BJ), and lies \numTiltZ{} and \numTiltS{}\,meV per f.u. below \Ctwo{} in the other two (Supplemental Table~S1).
The same cell also has an antipolar state, similar to one predicted recently \cite{LiuM2025}, which lies above or below the polar states depending on the treatment of dispersion (Supplemental Material, Sec.~S2).
In every treatment, a hydrostatic pressure or tension below \sxPressMax{}\,GPa, or a biaxial strain of at most \sxStrainMax{}\%, decides which of this state and \Ctwo{} has the lower energy (Supplemental Table~S2).
We start from a polar state because the nanowires show a net polarization.

\subsection{Shear of the joints during interlayer sliding}\label{sec:sliding}

\begin{figure*}[t]
\centering
\includegraphics[width=\textwidth]{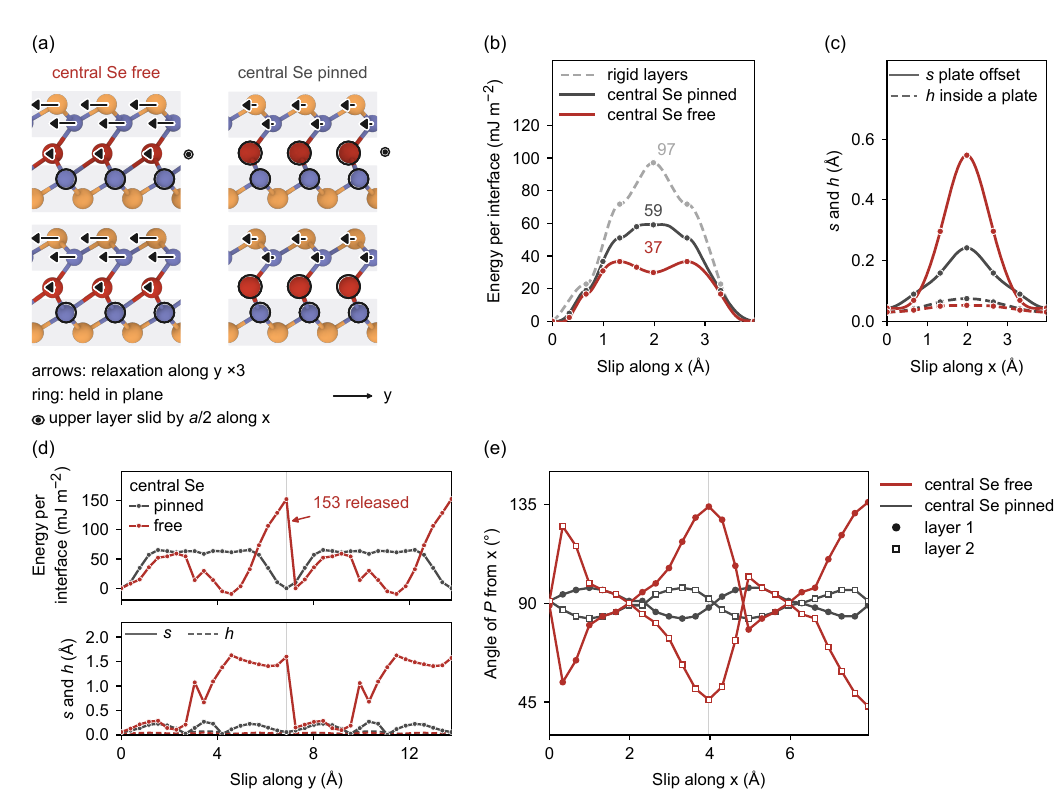}
\caption{Interlayer sliding with the central Se free or pinned, calculated with DFT in a cell of two layers. (a) Structures after the upper layer has slid by half a lattice constant along $x$, viewed along $x$. Arrows show the relaxation along $y$ at three times its size. (b) Energy per interface during sliding along $x$. Numbers give the barriers. (c) Plate offset $s$ and deformation $h$ on the same path, as root mean squares over the cell. At the halfway point, $s$ points along $y$. In (b) and (c), curves are periodic splines through the relaxed points and use the mirror symmetry of the path. (d) Energy, $s$ and $h$ during continued sliding along $y$. Shifts of a plate by whole lattice vectors are not counted in $s$. (e) Direction of $P$ in the two layers during continued sliding along $x$. Vertical lines in (d) and (e) mark one period.}\label{fig:sliding}
\end{figure*}

Sliding one layer over the next changes the interior of the layers (Fig.~\ref{fig:sliding}(a)).
For rigid layers, the barrier for sliding along $x$ is \numGamRigid{}\,\mJm{} per interface.
This value falls to \numGamPin{}\,\mJm{} when the layers relax with pinned central Se atoms and to \numGamFree{}\,\mJm{} when the central Se atoms relax as well (Fig.~\ref{fig:sliding}(b)).
Pinning the central Se atoms thus raises the barrier by \numPinRise{}\%.

The central Se atoms lower the barrier because they let the two plates of a layer shift against each other.
This shift is sideways.
Halfway along the path, the plate offset $s$ points along $y$, perpendicular to the sliding.
It reaches \numSfree{}\,\AA{} with free central Se atoms and \numSpin{}\,\AA{} with pinned ones (Fig.~\ref{fig:sliding}(a) and (c)).
Its component along $x$ stays below \sxSxMax{}\,\AA{} on the whole path.
The facing planes of neighboring layers can therefore pass each other on a path of lower energy.
The deformation $h$ inside the plates stays below \numHslip{}\,\AA{} in both cases.
The layers thus respond mainly at the joints.
This relative shift of the plates is the shear mode known from the transition between $\alpha$ and $\beta$ \cite{Huang2021}.
Friction calculations that hold the layers rigid or restrain their in-plane relaxation leave out this contribution.
For sliding along $y$ from the undisturbed state, pinning hardly changes the barrier (Supplemental Table~S3).

Continued sliding along $y$ leads to a different response (Fig.~\ref{fig:sliding}(d)).
Here each step starts from the relaxed structure of the previous one, so that the crystal can be trapped in strained structures.
With free central Se atoms, one plate of a layer stays behind while the other is carried along.
The energy then rises above that of the crystal with pinned atoms.
At the end of the period, this plate jumps forward in a single step, which releases \sxDropArea{}\,\mJm{} or \numDropCell{}\,meV per cell.
The two plates have then slipped past each other by one lattice constant, which restores the structure of the layer.
The same event occurs in every period.
With pinned central Se atoms, the energy returns smoothly to its initial value after each period.
Such stick-slip events are the usual source of dissipation in slow sliding, and a structural order parameter that is switched by the slider can enhance them \cite{Benassi2011}.
In this small cell, however, a plate can slip only as a whole.
In the larger cell of our MD simulations, such an event does not occur under drag.

During continued sliding along $x$, the polarization turns as well (Fig.~\ref{fig:sliding}(e)).
$P$ lies close to $y$ near the middle of each period and turns away from it, in opposite directions in the two layers, when the initial stacking is approached.
At the end of a period, the stacking is restored, but $P$ remains turned by about \siXturn{}$^\circ$ and the energy is lower than at the start.
The uniform state along $y$ is thus unstable in this cell as well.
Sliding allows the crystal to leave it without any electric field.
With pinned central Se atoms, $P$ stays within \numAngPin{}$^\circ$ of $y$.

\subsection{Polarization rotation in an ordered lattice}\label{sec:rotation}

\begin{figure*}[t]
\centering
\includegraphics[width=\textwidth]{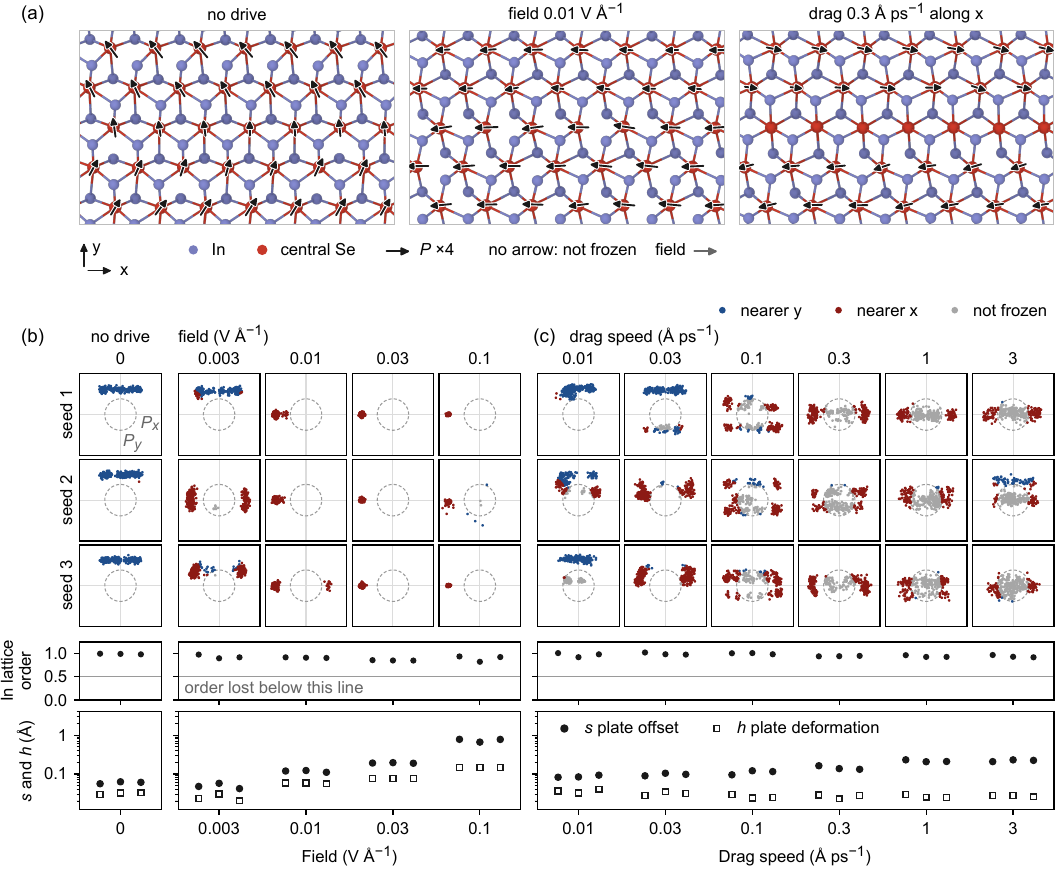}
\caption{Response to an electric field and to drag along $x$ in MD at 200\,K. (a) Part of one layer without drive, in a field and under drag, with the In and central Se atoms at their positions averaged over the last 50\,ps of the simulation. Arrows show $P$ where the offset is frozen, which means that its time average keeps at least half of its length. In the field, $P$ points against the field because the Se ions are negatively charged. (b) Field and (c) drag, with the undriven crystal on the left of (b). Each square shows one simulation and each dot one central Se atom. The position of the dot is $P$ averaged over the last 50\,ps and divided by the mean instantaneous length of $P$. The dashed circle at one half encloses the offsets that are not frozen. The lower panels show the order of the In lattice relative to its value before the drive and the root mean squares of $s$ and $h$ over the last 50\,ps, with one symbol per seed. The gray line marks the ratio below which the order is regarded as lost.}\label{fig:drive}
\end{figure*}

The MD simulations show how the polar crystal responds at finite temperature.
Without drive, it keeps its net polarization along $y$ at 200\,K for the full 500\,ps of our longest simulation (Supplemental Fig.~S1).
In every 50\,ps interval, more than 99\% of the central Se atoms keep an offset closer to $y$ than to $x$.
The offsets differ from those of the relaxed \Pc{} state, however.
The tilt from $y$ amounts to about $30^\circ$.
Neighboring rows form bands of equal tilt instead of alternating one by one (Fig.~\ref{fig:drive}(a)).

A field along $x$ rotates the polarization (Fig.~\ref{fig:drive}(a) and (b)).
At 0.003\,\VA{}, most central Se atoms turn toward $x$ in two of the three seeds, and at 0.01\,\VA{} all of them turn in every seed.
Drag along $x$ also turns the offsets toward $x$, in the absence of a field (Fig.~\ref{fig:drive}(c)).
At 0.01\,\Aps{}, half of the central Se atoms turn toward $x$ in one seed.
Most of them turn in two seeds at 0.03\,\Aps{} and in all three at 0.1\,\Aps{}.
The onset thus varies between seeds by about half an order of magnitude in the field and by about one order of magnitude under drag, where each seed also has its own set of layer velocities.
At higher drag speeds, a growing share of the central Se atoms no longer has a frozen offset.
Most of the frozen offsets still lie closer to $x$, except in one seed at 3\,\Aps{}.

The two drives differ in the net polarization.
A field of 0.01\,\VA{} or more aligns the offsets in one direction.
Drag turns them toward $+x$ in some bands and toward $-x$ in others.
At 0.1\,\Aps{} and above, the net offset falls below \sxNetDrag{}\% of the mean length of $P$, compared with at least \sxNetNone{}\% without drive.
The layers also slide before the polarization turns.
At 0.01\,\Aps{}, the registry between the layers is already lost, while the offsets in two of the three seeds still lie closer to $y$.

In the experiment, the sliding faults are displaced along \diry{} \cite{Modi2024}, which is perpendicular to the current.
We therefore also dragged the layers along $y$, at 0.1 and 0.3\,\Aps{}.
Most of the frozen offsets again turn toward $x$, and the lattice stays ordered (Supplemental Table~S9).
The share of frozen offsets varies strongly between these simulations, which prevents a quantitative comparison of the two directions.

The lattice remains ordered under both drives.
Relative to its initial value, the order of the In lattice stays above \numRfield{} in every field and above \numRdrag{} at every drag speed.
Except for the slip described below, every Se atom also keeps its In neighbors.
The strongest field is 10 times the field at which $P$ has turned in all seeds.
In every field, the mean spacing of the layers stays within \numSpField{}\% of its undriven value.

For the drag, the comparison is limited to speeds at which the van der Waals gaps stay closed.
At speeds up to 0.3\,\Aps{}, the mean spacing of the layers changes by less than \numSpSlow{}\%, and no gap becomes wider than \numGapSlow{}\,\AA{}, compared with \numGapZero{}\,\AA{} without drive.
This speed is three times the speed at which $P$ has turned in all seeds.
At 1 and 3\,\Aps{}, the mean spacing increases by \numSpFastMin{} to \numSpFastMax{}\%, and the widest gaps reach \numGapFastMin{} to \numGapFastMax{}\,\AA{}.
Layers that move apart shear each other less.
The order at these two speeds is therefore only a qualitative result.

At 410\,K, the offsets of the model have no net direction before the field is applied.
Fields up to 0.03\,\VA{} again turn them toward $x$.
The order of the In lattice then stays above \sxHotR{} in the one seed that we studied (Supplemental Material, Sec.~S9).
At 0.1\,\VA{}, the atoms begin to move away from their initial positions after about \sxHotJump{}\,ps, before the crystal heats up.
The order is lost within \sxHotLost{}\,ps while the temperature rises rapidly.
At 0.3\,\VA{}, the order is lost within 1\,ps.
Because the charges in the model are constant, the field continues to do work on ions that have left their sites.
The heating in the model therefore has no limit.
These two simulations do not show whether a real crystal would lose its order in such fields.
At this temperature, we can establish the order only for fields up to 0.03\,\VA{}.

At 200\,K, the lattice stays ordered at drives well above those that turn the polarization.
In the strongest field, one of the four layers in each seed slips internally.
Its upper plate moves together with the central Se atoms along $-x$ relative to the lower plate, by one lattice constant in two seeds and by two in the third.
After the slip, the atoms occupy equivalent sites, $P$ points along $x$ as in the other layers, and both plates remain intact.
Even under this field, the crystal gives way at the joints and keeps the order of the In lattice.

Inside the layers, the two drives act differently (lower panels of Fig.~\ref{fig:drive}(b) and (c)).
Under drag, the plate offset $s$ reaches more than twice its undriven value at 0.3\,\Aps{} and grows further at higher speeds, whereas the deformation $h$ inside the plates remains between \numHdragMin{} and \numHdragMax{}\,\AA{}, close to its undriven value.
As in the DFT calculations, the layers respond to sliding at the joints and the plates hardly deform.
A field, which acts on every ion, deforms the plates as well.
At 0.01\,\VA{}, both $s$ and $h$ are about twice their undriven values, and at 0.1\,\VA{} $s$ is about five times as large as $h$.

Different domain patterns remain after the two drives (Fig.~\ref{fig:drive} and Supplemental Fig.~S2).
In our periodic cell, the layers of the starting state contain walls between bands of opposite tilt.
A field of 0.01\,\VA{} removes these walls in \numSwept{} of the \numLayers{} layers, whereas drag, which does not favor one sign of $P$, largely keeps the walls and turns the offsets in the bands toward $+x$ and $-x$.
Such stripes resemble the striped order observed in $\beta'$-\InSe{} \cite{Xu2020,Chen2021}, and in our DFT calculations stripes several rows wide have nearly the same energy as the uniform \Ctwo{} state.
Calculations for a single layer likewise found that antiparallel stripes with widths of two to six unit cells differ by less than 10\,meV per f.u. \cite{WuZ2023}.

\subsection{Energy transfer through the joints}\label{sec:lock}

\begin{figure*}[t]
\centering
\includegraphics[width=\textwidth]{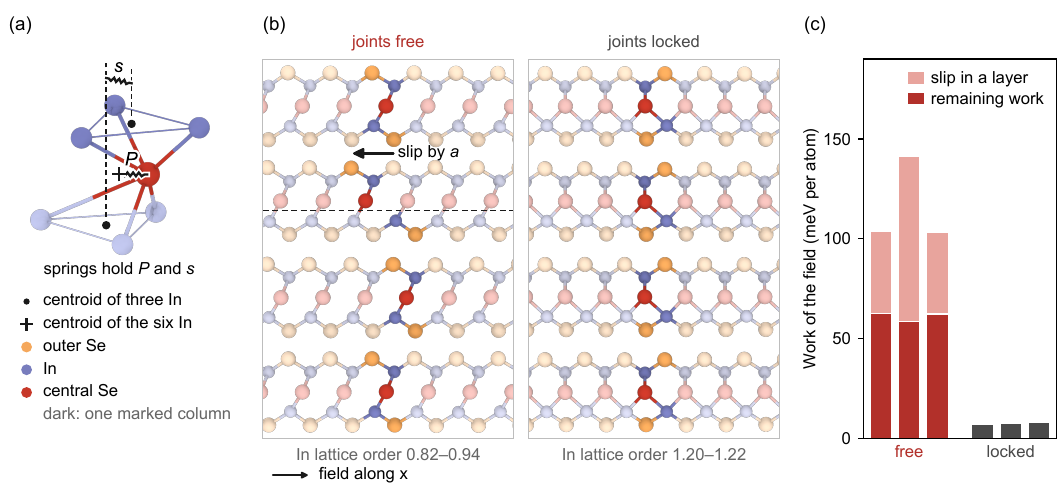}
\caption{Response to a field of 0.1\,\VA{} with free and locked joints in MD at 200\,K. (a) Springs that lock a joint, drawn on the joint of Fig.~\ref{fig:states}(b) seen from the side. One spring holds $P$. The other holds $s$, which is the in-plane distance between the centroids of the three In above and the three In below the central Se and does not include their separation in height. $P$ is drawn at twice and $s$ at eight times its size. (b) One row of atoms of the crystal viewed along $y$, at positions averaged over the last 50\,ps of one seed. The atoms that formed one vertical column at the start are drawn dark. The dashed line marks the plane on which one layer has slipped by one lattice constant $a$. The layers have also moved relative to each other. The numbers give the range of the In lattice order over three seeds. (c) Work done by the field in 100\,ps, with one bar for each seed. Light parts show the work done by the slip in one layer, and dark parts show the remaining work.}\label{fig:lock}
\end{figure*}

To find out where the energy of the field enters the crystal, we locked $P$ and $s$ at every joint and applied the strongest field again (Fig.~\ref{fig:lock}(a)).
In the free crystal, one layer slips internally (Fig.~\ref{fig:lock}(b)).
This slip takes up about \numWslip{}\,meV per atom for each lattice constant.
The remaining work amounts to \numWrotMin{} to \numWrotMax{}\,meV per atom (Fig.~\ref{fig:lock}(c)).
Part of the remaining work rotates $P$.
In fields of 0.01 and 0.03\,\VA{}, which also complete the rotation, the work corresponds to \sxWrotScaledMin{} to \sxWrotScaledMax{}\,meV per atom when it is scaled to the strongest field.
The rest is spent on a further increase of $P$, $s$ and $h$.
Locked joints prevent the rotation and the slip, and the field then does only \numWfieldMin{} to \numWfieldMax{}\% of the work that it does in the free crystal.
Almost all the energy that the crystal takes from the field thus enters through the joints.

The In lattice stays ordered in the locked crystal as well.
This result is expected, because the lock keeps most of the energy out of the crystal.
The lock also suppresses the thermal motion of the joints, which raises the measured order to between \numRlockMin{} and \numRlockMax{} with and without the field.
The comparison shows how the field couples to the crystal.
The evidence for the stability of the lattice comes from the free crystal.

For the drag, the same comparison is inconclusive.
With locked joints, the dragged layers repeatedly move apart instead of sliding with closed gaps (Supplemental Material, Sec.~S8).
For sliding, the role of the joints therefore follows from the DFT calculations of Sec.~\ref{sec:sliding}, in which the plates shift against each other at the joints.

The stiffness of the layers is consistent with this picture.
From the force constants of the potential, we calculated the stiffness for each in-plane displacement with all other atoms free to relax (Supplemental Table~S11).
Sliding between the layers is the softest motion, the displacements $P$ and $s$ at the joints are stiffer, and deformation inside the plates is the stiffest.

\section{Discussion}\label{sec:discussion}

Our results separate two processes that occur together in the experiment.
Polarization in \bpp{} rotates easily because the polar state along \diry{} is metastable and because the rotation requires only a motion of the joints.
In our simulations, the lattice stays ordered at drives above those that turn the polarization, and the In--Se plates deform less than any other part of the crystal.
A single rotation of the polarization therefore does not damage a defect-free lattice within the time of the simulations.

The joints also provide a plane for slip.
In layered semiconductors such as InSe, plastic deformation has been assigned to gliding between the layers and to slip across them \cite{Wei2020,GaoZ2022}, or to a martensitic transformation \cite{SunY2024}.
In our simulations of \bpp{}, the strongest field moves one plate of a layer over the other by whole lattice constants, and the layer keeps its structure.
The DFT calculations show the same kind of slip during continued sliding along \diry{}.

The two drives reach the joints by different routes.
An electric field acts on the charged ions, and nearly all of its work passes through the joints.
Sliding acts at the van der Waals gaps, and the layers respond to it at the joints.
Both drives turn the offsets toward \dirx{}, but only the field gives them a common direction.
Under drag along \diry{}, the direction in which the sliding faults of the experiment are displaced \cite{Modi2024}, most of the frozen offsets turn the same way.
In the model, sliding along either direction thus destroys the net polarization along \diry{}.
Since a current produces a field and a carrier wind force at the same time, either of them may start the rotation.
This picture agrees with the rotation of the polarization that Modi et al.\ proposed as an early step in their nanowires \cite{Modi2024}.
In gold nanocrystals, an in situ experiment has shown that a current pulse moves twin boundaries even where the wind force has no component along the slip direction \cite{LiX2022}, so that several effects of a current have to be told apart.
For \bpp{}, a field applied without a current would show whether the field alone starts the rotation.

Rotation alone does not explain the amorphization, however.
In a defect-free crystal under uniform drive, the lattice remains ordered at drives above the onset of rotation.
The nanowires contain periodic layers rich in vacancies, and their sliding faults and domains are distributed unevenly \cite{Modi2024}.
If these features are essential, amorphization of \bpp{} requires vacancies or nonuniform sliding in addition to the rotation.
In our defect-free model, bands of 3R stacking do not stay in place.
Inserted into the 1T crystal, such bands spread over the whole cell within \sxFaultT{}\,ps at 200\,K while the In lattice remains ordered (Supplemental Material, Sec.~S10).
In devices made of $\beta'$-\InSe{}, Se vacancies are known to migrate in an electric field \cite{Long2025}.
In calculations, these vacancies also change the preferred stacking of the layers \cite{Zheng2026}.
Excited carriers, which can amorphize $\alpha$-\InSe{} nanowires under laser light \cite{Mafi2012}, are also absent from our model.
Simulations that contain sliding faults together with vacancies that can hold them in place could test this condition directly.

Several features of the model affect the comparison with experiment.
Each simulation follows one rotation of the polarization for 100\,ps in a cell that is a few nanometers wide.
A disorder that builds up over longer times or many rotations, as proposed for the nanowires \cite{Modi2024}, is beyond the reach of these simulations.
Most of our simulations are run at 200\,K because the model loses the polar state along \diry{} at slightly higher temperatures, whereas the nanowires keep it at room temperature.
Modi et al.\ attributed the ferroelectric order in the nanowires partly to their shape and surface strain, which are absent from a periodic bulk cell.
The fields that rotate $P$ within 100\,ps exceed the experimental ones of 10 to 50\,kV\,cm$^{-1}$ \cite{Modi2024} by one to two orders of magnitude, as is common when switching has to occur within the time of a simulation \cite{Falletta2025,Dai2025}.
In simulated bilayers of boron nitride, the polarization reverses through moving domain walls \cite{HeR2024,Ke2025}, which lower the switching field by two orders of magnitude \cite{HeR2024}.
These walls are at least ten nanometers wide and would not fit into our cell.
The Born effective charges are kept constant, although they change when $P$ rotates.
Constant charges also limit the fields that can be studied near the temperature of the experiment.
Models in which the charges follow the local structure \cite{Ke2025} and potentials that learn the electric response \cite{ZhangY2023,Falletta2025,Stocco2025} or the charge distribution \cite{Ko2026} could remove both limitations.

\section{Conclusions}\label{sec:conclusions}

We have studied how the polarization of \bpp{} responds to an in-plane electric field and to interlayer sliding.
The uniform polar state along \diry{} is a saddle point, and the tilted states next to it are metastable.
Both drives displace the central Se atoms and turn the polarization toward \dirx{} while the In lattice remains ordered.
A field aligns the polarization in one direction and works almost entirely through the joints, whereas sliding leaves bands of opposite polarization.
The In--Se plates deform least under either drive.
A single rotation of the polarization thus leaves the lattice of a defect-free crystal intact on the time scale of the simulations.
Near the temperature of the experiment, this is established only for the weaker fields.
The results do not exclude damage that accumulates over longer times or repeated rotations.
To explain how the crystal becomes amorphous, vacancies, nonuniform sliding or excited carriers should be considered.

\begin{acknowledgments}
This work was supported by the Henan Academy of Sciences Scientific and Technological Research Project (Grant No.~242217018) and the Mid-to-Long-Term Visiting Scholar Program of Henan Academy of Sciences (Grant No.~20262617001).
\end{acknowledgments}

\section*{Data Availability}

The data that support the findings of this article are included in the article and its Supplemental Material.
The trained potential, the trajectories and the code are available from the author upon reasonable request.

\section*{Conflicts of Interest}

The author declares no conflict of interest.

\section*{AI Use Disclosure}

The author used Claude Opus 5.5 and 5.6 (Anthropic) in Claude Code to write and run the scripts for the simulations, the data analysis and the figures, to search the literature, and to draft and revise the text of the article and of the Supplemental Material.
The author set the research question, chose the methods, directed the work of the tool and decided on the conclusions.
The author checked the generated content manually.
All figures were plotted by scripts from the simulation data, and no image was created or altered with generative artificial intelligence.
The author takes full responsibility for the content of the article.

\end{document}